\documentclass[
    reprint,
    amsmath,
    amssymb,
    aps
]{revtex4-2}

\usepackage{graphicx}
\usepackage{dcolumn}
\usepackage{bm}
\usepackage{bbm}
\usepackage{hyperref}
\usepackage{algorithm}
\usepackage{algpseudocode}
\usepackage{quantikz}
\usepackage{tikz}
\newcommand{\outpr}[2]{\vert{#1}\rangle\langle{#2}\vert}
\newcommand{\inpr}[2]{\langle{#1}\vert{#2}\rangle}
\newcommand{\expv}[1]{\langle{#1}\rangle}

\begin{document}

\title{Quantum Adaptive Sensing Protocol: \\
Procedure, Simulations, and NMR demonstration}

\author{Swapnil Manna}
\email{swapnil.manna@students.iiserpune.ac.in}
\affiliation{Department of Physics and NMR Research Center,\\
Indian Institute of Science Education and Research, Pune 411008, India}

\author{Vishal Varma}
\email{vishal.varma@students.iiserpune.ac.in}
\affiliation{Department of Physics and NMR Research Center,\\
Indian Institute of Science Education and Research, Pune 411008, India}

\author{T. S. Mahesh}
\email{mahesh.ts@iiserpune.ac.in}
\affiliation{Department of Physics and NMR Research Center,\\
Indian Institute of Science Education and Research, Pune 411008, India}

\date{\today}

\begin{abstract}
Quantum sensing has emerged as one of the most successful demonstrations of quantum technologies in the NISQ era, achieving precision measurements beyond the capabilities of classical sensing by exploiting quantum mechanical properties. However, maximal utilization of these properties requires preparation of the optimal probe state, which demands computational cost for identifying the optimal state as well as implementation cost for realizing it.   
Here we introduce the Quantum Adaptive Sensing PRotocol (QASPR), a simple all-quantum scheme, where the feedback from measurement outcomes is used to steer the quantum system towards states having higher quantum Fisher information. We first demonstrate the protocol with up to six qubits initialized in pure states on the IBM AER simulator.  We then extend QASPR for mixed states and demonstrate its performance for up to six qubits via numerical simulations.  Finally, we experimentally demonstrate the protocol on a two-qubit NMR register and show the adaptive preparation of the GHZ state for $z$-field sensing.

\end{abstract}

\maketitle

\section{Introduction}
Sensing or metrology is the process of estimating an unknown physical quantity $\Omega$ by measuring a parameter of a system that interacts with it \cite{degen_quantum_2017}. 
According to the Rao-Cram{\'e}r bound \cite{MR15748,cramer1999mathematical}, the precision $\Delta \Omega$ is limited by $(\Delta \Omega)^2 \ge 1/I$, where $I$ is the Fisher information \cite{Fisher_1925,pathak_introduction_1992,braunstein_statistical_1994}.  For $N$ independent measurements, $I$ scales as $N$, thus leading to the shot-noise scaling or the standard quantum limit (SQL) of precision $(\Delta \Omega)^2 \ge 1/N$ \cite{SQL_first_appearance, beating_sql}.

Quantum sensing or quantum metrology promises higher precision than classical sensing by harnessing quantum mechanical properties such as coherent superposition states, entanglement, and other quantum correlations \cite{degen_quantum_2017,entang_useful, entang2, entang_classic, entang_hl_relation}.  
A standard quantum sensing protocol contains four stages, namely (i) preparation: the probe is prepared in a metrologically optimal state that maximizes its quantum Fisher information (QFI) $I_Q$; (ii) interaction or encoding: the probe interacts with the target field or perturbation to encode the parameter of interest $\Omega$ into its quantum state; (iii) measurement: the evolved state is then measured in a basis that extracts maximum information about $\Omega$; and (iv) estimation: the obtained measurements are then processed using adequate statistical measures to recover the value of $\Omega$ \cite{noauthor_end--end_nodate}.  

Once the direction of the field is known, one can calculate the optimal state that needs to be prepared before the sensing process can start. For example, in $N$-qubit Ramsey interferometry for estimating a $z$-field, the GHZ state
\begin{align}
\ket{G_{\phi}} = \frac{\ket{0^{\otimes N}}+e^{i\phi}\ket{1^{\otimes N}}}{\sqrt{2}}
\label{eq:gphi01}
\end{align}
with an arbitrary relative phase $\phi$, is the optimal probe state, whose QFI scales quadratically with the number of qubits, i.e., $I_Q \propto N^2$ \cite{degen2017quantum}. Consequently, it enables a precision scaling of $(\Delta \Omega)^2 \ge 1/N^2$
corresponding to the Heisenberg limit (HL) \cite{hl_discuss,braunstein_statistical_1994,Quantum_metro_seth}.
While there have been several experimental efforts to achieve the HL \cite{alexander2026,conan2025,asthana2026efficientmanybodyshadowmetrology,hl_1,hl_2,hl_3}, the preparation of an optimal state for quantum sensing is often a nontrivial task and may involve classical preprocessing and sophisticated quantum optimization methods \cite{noauthor_end--end_nodate}.

Recently, a feedback-based algorithm for quantum optimization (FALQON) was proposed \cite{magann_feedback-based_2022}, introducing a measurement-based feedback strategy to solve combinatorial optimization problems. Starting from a broad range of initial states, the algorithm ensures monotonic convergence to the ground state of a problem Hamiltonian by iteratively constructing parameterized quantum circuits, whose parameters are assigned based on measurement outcomes after each iteration.
There have been several experimental implementations of FALQON in a variety of registers, including neutral atoms \cite{PhysRevA.109.062603}, NMR qubits \cite{7pjs-146q, mx49-b924}, and superconducting qubits \cite{rahman2026feedback}.
Motivated by this approach, we describe here an all-quantum scheme, the Quantum Adaptive Sensing PRotocol (QASPR), where feedback from measurement outcomes is used to steer the quantum system towards states having higher QFI.

While there have been previous reports on quantum sensing using feedback, most of them rely on classical optimization. In particular, Yang et. al. \cite{yang_probe_2020} proposed a closed-loop learning protocol in which a Nelder-Mead optimizer \cite{nelder_simplex_1965} is used to iteratively update the control pulses for the preparation of a probe state based on experimentally obtained purity loss. Laflamme and coworkers \cite{yang_hybrid_2021} proposed a hybrid quantum-classical GRAPE framework, where experimentally evaluated QFI and its gradients are fed to a classical optimizer to iteratively improve the control sequence. The complexity of such implementations based on classical optimization increases rapidly with the number of qubits. Therefore, it is desirable to develop an all-quantum scheme where the feedback parameter is extracted directly from the sensing probe itself.  This is the main motivation of the present work.


\begin{figure*}[t]
\centering

\begin{minipage}[t]{0.27\textwidth}
\vspace{0pt}
\textbf{(a)}
    \centering
    
    \includegraphics[width=\linewidth]{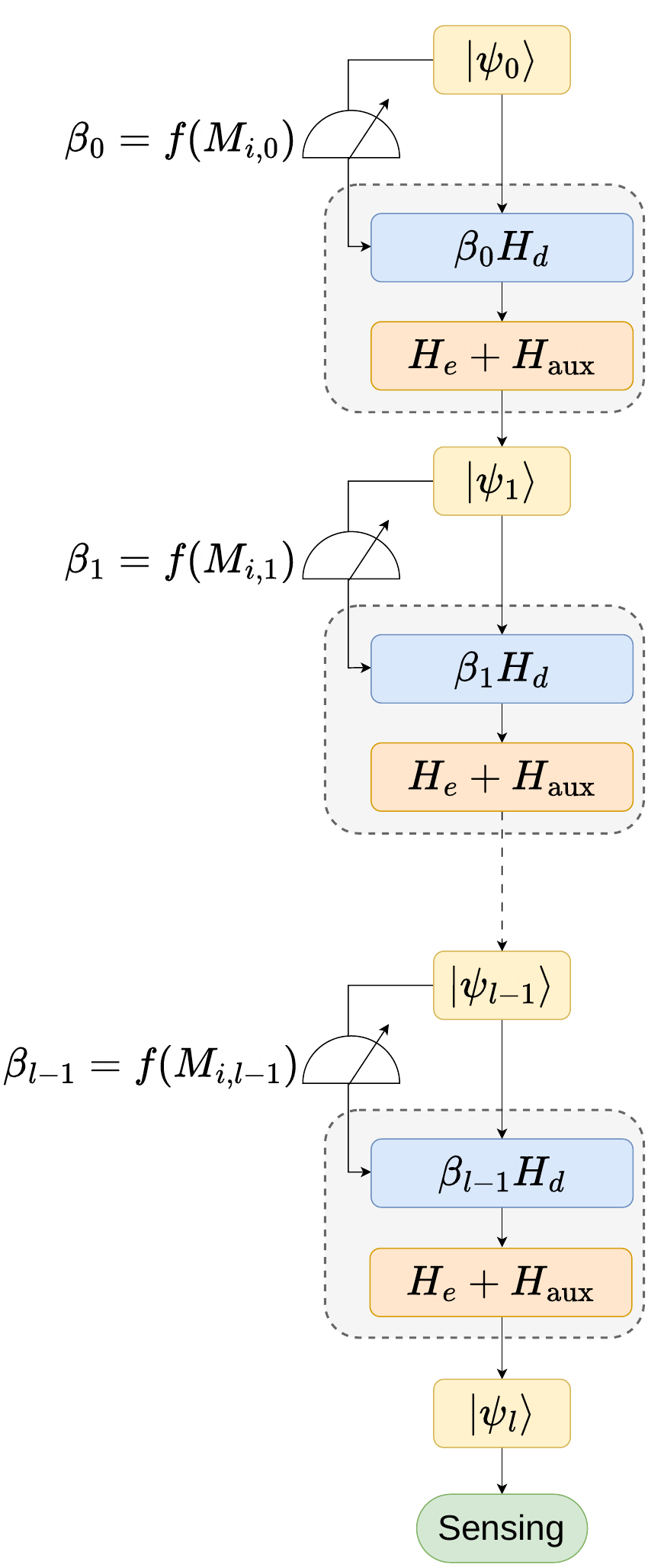}
\end{minipage}
\hfill
\begin{minipage}[t]{0.30\textwidth}
\vspace{0pt}
\textbf{(b)}
    \centering
\[
\begin{quantikz}
\lstick{$q_1$} &  \gate{H} & \meter{} \\
\lstick{$q_2$}      & \qw      & \meter{}
\end{quantikz}
\quad
\left.\vphantom{\begin{matrix}a\\a\end{matrix}}\right\}
\quad \langle \sigma_{x1}\sigma_{z2}\rangle
\]

\[
\begin{quantikz}
\lstick{$q_1$} & \qw      & \meter{} \\
\lstick{$q_2$}       & \gate{H} & \meter{}
\end{quantikz}
\quad
\left.\vphantom{\begin{matrix}a\\a\end{matrix}}\right\}
\quad \langle \sigma_{z1}\sigma_{x2}\rangle
\]

\[
\begin{quantikz}
\lstick{$q_1$}  & \gate{H} & \meter{} \\
\lstick{$q_2$}      & \gate{H} & \meter{}
\end{quantikz}
\quad
\left.\vphantom{\begin{matrix}a\\a\end{matrix}}\right\}
\quad \langle \sigma_{x1}+\sigma_{x2}\rangle
\]

\[
\begin{quantikz}
\lstick{$q_1$}   & \qw & \meter{} \\
\lstick{$q_2$}    & \qw & \meter{}
\end{quantikz}
\quad
\left.\vphantom{\begin{matrix}a\\a\end{matrix}}\right\}
\quad \langle \sigma_{z1}+\sigma_{z2}\rangle, \langle \sigma_{z1}\sigma_{z2}\rangle
\]
\end{minipage}
\hfill
\begin{minipage}[t]{0.27\textwidth}

\vspace{0pt}
\textbf{(c)}
    
    \centering
\[
\begin{quantikz}[wire types={q,n,q,n,q},  row sep=0.15cm]
\lstick{$q_1$}  & \qw      & \meter{} \\
\lstick{$\vdots$}             & \vdots   & \vdots   \\
\lstick{$q_j$}                 & \gate{H} & \meter{} \\
\lstick{$\vdots$}               & \vdots   & \vdots   \\
\lstick{$q_N$}                 & \qw      & \meter{}
\end{quantikz}
\quad
\left.\vphantom{\begin{matrix}a\\a\\a\\a\\a\end{matrix}}\right\}
\quad \langle O_1\rangle
\]

\[
\begin{quantikz}[wire types={q,n,q},row sep=0.2cm]
\lstick{$q_1$}  & \gate{H} & \meter{} \\
\lstick{$\vdots$}              & \vdots   & \vdots   \\
\lstick{$q_N$}                  & \gate{H} & \meter{}
\end{quantikz}
\quad
\left.\vphantom{\begin{matrix}a\\a\\a\\a\\a\end{matrix}}\right\}
\quad \langle O_2\rangle
\]

\[
\begin{quantikz}[wire types={q,n,q}, row sep=0.2cm]
\lstick{$q_1$} & \qw & \meter{} \\
\lstick{$\vdots$}              & \vdots & \vdots \\
\lstick{$q_N$}                  & \qw & \meter{}
\end{quantikz}
\quad
\left.\vphantom{\begin{matrix}a\\a\\a\\a\\a\end{matrix}}\right\}
\quad \langle O_3\rangle, ~ \langle O_4\rangle
\]
\end{minipage}
\caption{(a) The QASPR flowchart. (b) Four measurements required for the 2-qubit sensing with $H_e = \Omega (\sigma_{z1}+\sigma_{z2})$ and $H_d = \sigma_{y1}+\sigma_{y2}$. (c) Three types of measurements required for $N$-qubit sensing with $H_e = \Omega \sum_i \sigma_{zi}$ and $H_d = \sum_i \sigma_{yi}$.  Note that $M_{i,j}$ are implemented by first applying appropriate basis rotations  followed by computational-basis measurements.}
\label{fig:flowchart}
\end{figure*}


In QASPR, we start from an experimentally convenient probe state $\ket{\psi_0}$ and let it evolve under the encoding Hamiltonian, followed by measurement of predetermined observables.  From the resulting expectation values, we find the strength of a drive Hamiltonian that needs to be applied to the probe in order to increase its QFI.  Thus, each iteration constitutes evolution of the probe state under the encoding Hamiltonian followed by measurement and the application of the corresponding drive.  Thus, iteratively, the QFI of the probe state increases, gradually bringing it closer to the optimal sensing state.

In the following section, we describe the theory of QASPR.  In Sec. III, we describe QASPR implementations in multiqubit registers with up to six qubits using the IBM AER simulator.  In Sec. IV, we extend QASPR to mixed initial states. In Sec. V, we describe the implementation of QASPR in a two-qubit NMR register, and finally in Sec. VI, we discuss the results and conclude.

\begin{figure*}
    \centering
    \includegraphics[width=0.95\linewidth]{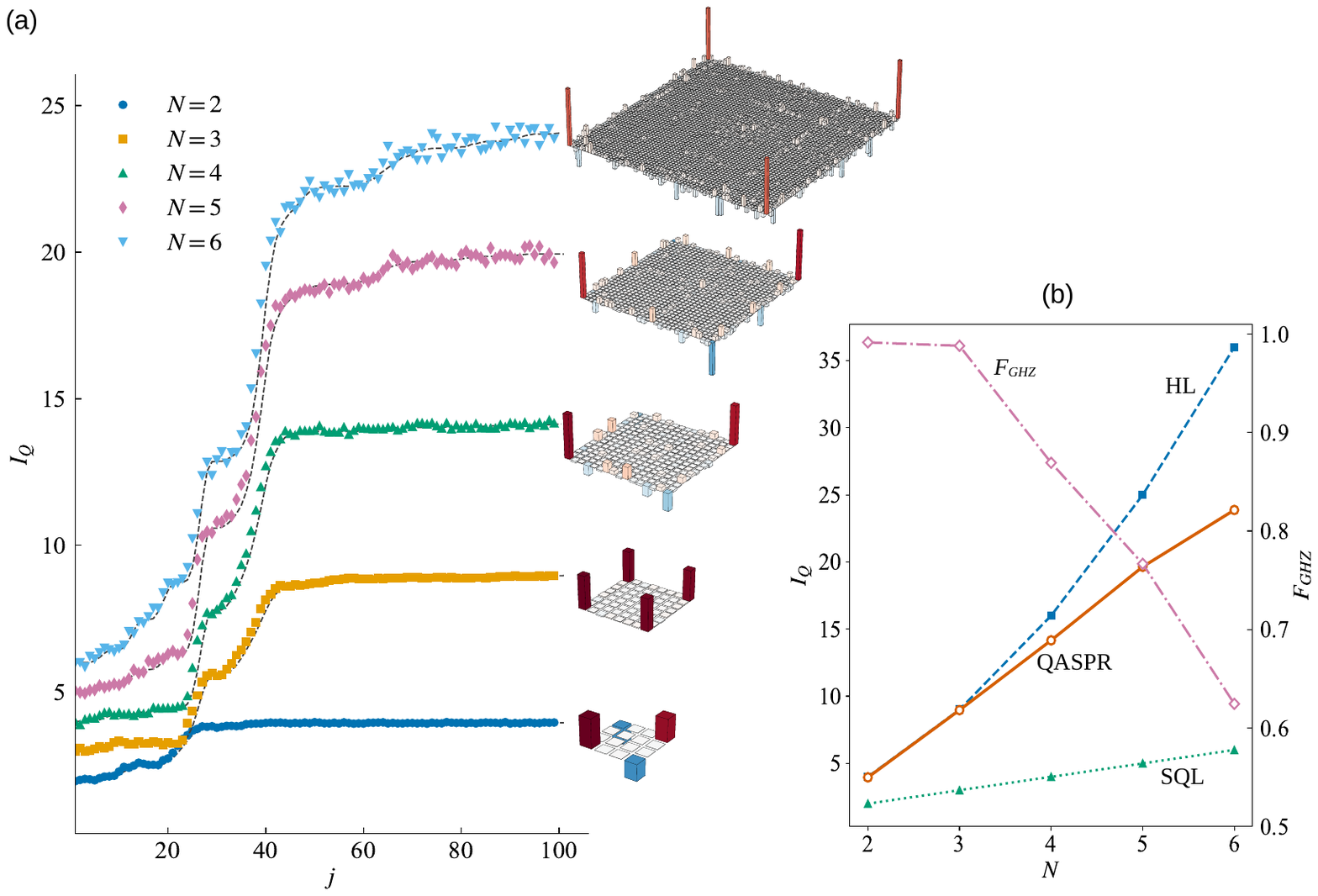}
    \caption{QASPR implementations with IBM Qiskit AER simulator for $N=2$ to $6$ qubits each starting from $\ket{+^{\otimes N}}$ state.  (a) QFI $I_Q$ monotonically increases with iterations $j$ before saturating by approaching the GHZ state (real parts of the density matrices are shown in the bar plots).  (b) The QASPR QFI value for $j=100$ versus register size $N$ compared with SQL and HL scaling. Also shown are the fidelities $F_{GHZ}$.}  
    \label{fig:AERpurestate}
\end{figure*}

\section{Quantum Adaptive Sensing PRotocol (QASPR)}

QFI of a general quantum state $\rho_f = \sum_i \lambda_i \ket{\psi_i}\bra{\psi_i}$ 
is given by
\cite{noauthor_quantum_nodate},
\begin{gather}
I_Q(\rho,H_e) = 2\sum_{i,j} \frac{(\lambda_i -\lambda_j )^2}{\lambda_i + \lambda_j} |\bra{\psi_i} H_e\ket{\psi_j}|^2.   
\label{eqn_generalQFI}
\end{gather}
Here $H_e$ is the encoding Hamiltonian between the system and the sensing field.
For a pure state, the above expression simplifies to
\begin{align}
I_Q(\ket{\psi(t)},H_e)
&= 4(\Delta H_e)^2 = 4\Big(\langle H_e^2\rangle
-\langle H_e\rangle^2\Big).
\label{Eq.Iq.var}
\end{align}
The maximal QFI is achieved by the state \cite{sudha_dicke_2026, maximal_state}
\begin{align}
\ket{G_{\phi}} = \frac{\ket{\Psi_\mathrm{max}}+e^{i\phi}\ket{\Psi_\mathrm{min}}}{\sqrt{2}},
\end{align}
where $\ket{\Psi_\mathrm{max}}$ and $\ket{\Psi_\mathrm{min}}$ are the eigenstates corresponding to the maximum and minimum eigenvalues $\lambda_\mathrm{max}$ and $\lambda_\mathrm{min}$ and $\phi$ is a relative phase.  Note that Eq. \ref{eq:gphi01} is the special case of the above form.
 
The probe state $|\psi(t)\rangle$ evolves under the total Hamiltonian $H(t) =  H_e + H_\mathrm{aux} + \beta(t)H_d$ as (in $\hbar=1$ units)
\begin{equation}
i\partial_t|\psi(t)\rangle = H(t)|\psi(t)\rangle,
\label{schroeq}
\end{equation}
where  $H_{d}$ is a drive Hamiltonian chosen such that $[ H_d, H_e]\neq 0$ and $H_\mathrm{aux}$ is the auxiliary Hamiltonian, if any, also satisfying $[ H_e, H_\mathrm{aux}] = 0$.
Since our goal is to maximize $I_Q$, we look for a control sequence $\beta(t)$ that ensures
\begin{equation}
\partial_t{I}_Q(t) \geq 0, \qquad \forall t\geq 0.
\label{Eq.dbydtofIq}
\end{equation}
Differentiating the two terms on the rhs of Eq. \ref{Eq.Iq.var} and using the identity $\partial_t\expv{O} = i\expv{[H(t),O]}$ for any fixed Hermitian operator $O$, we obtain
\begin{gather}
\partial_t I_Q(t) = \beta(t)A(t),~\mbox{where}
\nonumber \\
A(t) = 4 \Big(\langle i[H_d,\hat H_e^2]\rangle  - 2\langle H_e\rangle\langle i[H_d,H_e]\rangle\Big)
\end{gather}
is a real scalar quantity.
Therefore, choosing  $\beta(t) = c A(t)$, with a positive constant $c$, ensures
the positivity of $\partial_t I_Q(t)$, as required in Eq. \ref{Eq.dbydtofIq}.
This provides an iterative measurement-based feedback protocol for constructing the control sequence $\beta(t)$ that monotonically increases QFI with each iteration.

In practice, we start from a convenient initial state $\ket{\psi_0}$, discretize the drive $\beta(t)$ into piecewise constant segments $\{\beta_0,\beta_1,\cdots,\beta_l\}$, and estimate them via
\begin{align}
\beta_j &=  4c \Big(\langle i[H_d,\hat H_e^2]\rangle_{\psi_{j-1}}  - 2\langle H_e\rangle_{\psi_{j-1}}\langle i[H_d,H_e]\rangle_{\psi_{j-1}}\Big)
\nonumber \\
& = 4c (M_{1,j-1} - 2 M_{2,j-1} M_{3,j-1}),
\label{eq:betaj}
\end{align}
where we have used the Trotter approximation for decomposing $H(t)$ \cite{trotter}.

\begin{figure*}
    \centering
    (a)
        \includegraphics[width=0.3\linewidth]{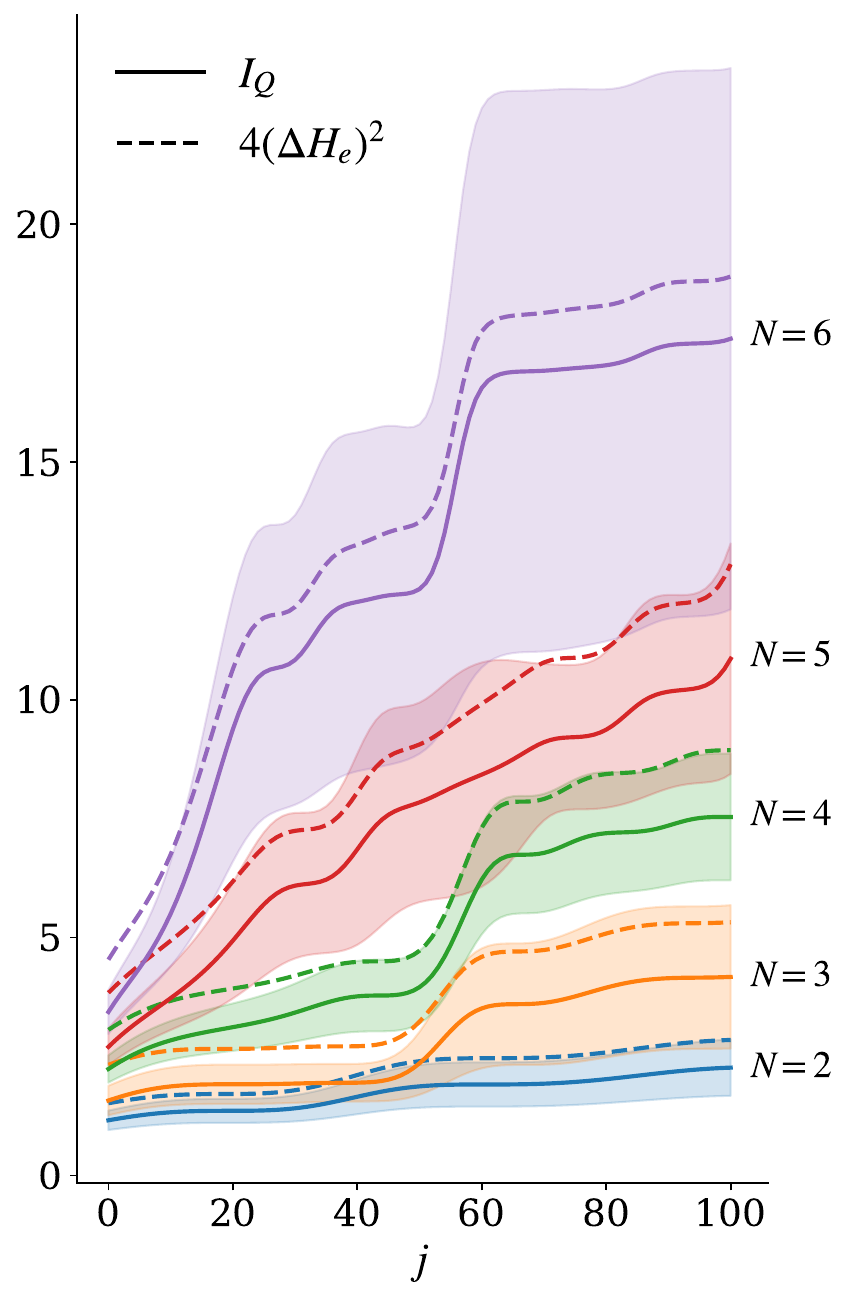}
    (b)
        \includegraphics[width=0.3\linewidth]{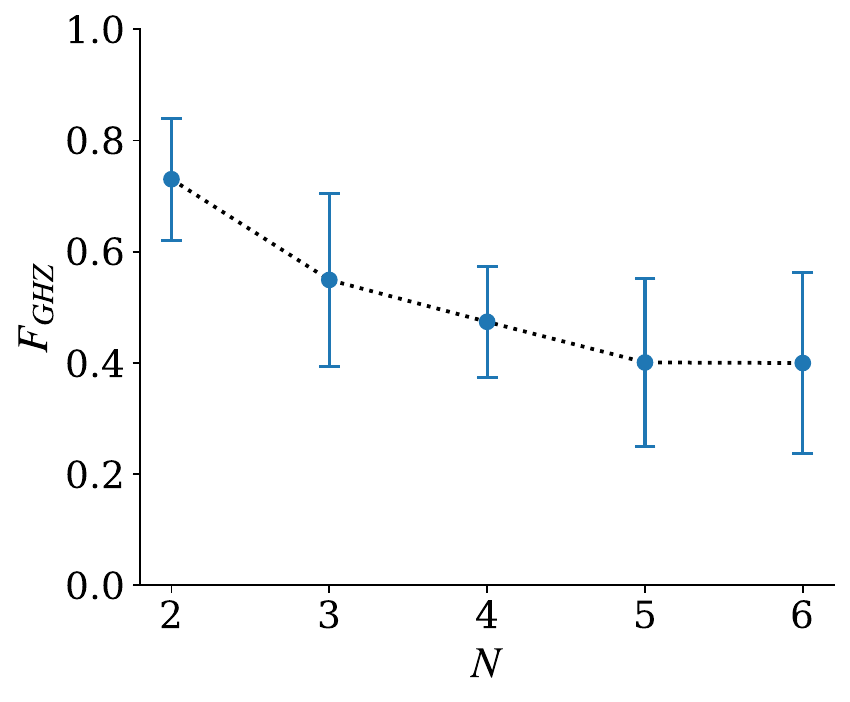}
    \caption{(a) Evolution of $I_Q$ with the number of iterations for mixed states of 2–6 qubits. The shaded bands represent the range obtained over the sampled ensemble. (b) Fidelity $F_\mathrm{GHZ}$ at the end of 100 iterations.  Here error bars indicate the fidelity range over the sampled ensemble.}
    \label{fig:mixed}
\end{figure*}

Consider $z$-field sensing, say for 
\begin{align}
H_e = \Omega \sum_i \sigma_{zi}  ~~ \mbox{and} ~~
H_d = \sum_i \sigma_{yi},
\label{eq:zfieldsensing}
\end{align}
where
$\sigma_{\alpha i}$ denotes the $i$th qubit's Pauli
operator $\sigma_\alpha$.
From Eqs. \ref{eq:betaj} and \ref{eq:zfieldsensing}, we obtain
\begin{align}
    M_{1,j-1} &= -2\sum_{ik} \left\langle  \sigma_{xi}\sigma_{zk} + \sigma_{zi}\sigma_{xk} \right\rangle_{\psi_{j-1}} = 
    -2\expv{O_1}_{\psi_{j-1}},
    \nonumber \\
    M_{2,j-1} &= -2\sum_i \left \langle  \sigma_{xi} \right \rangle_{\psi_{j-1}}=-2\expv{O_2}_{\psi_{j-1}},
    ~\mbox{and}
    \nonumber \\
    M_{3,j-1} &= \sum_i \left \langle  \sigma_{zi} \right \rangle_{\psi_{j-1}} =
    \expv{O_3}_{\psi_{j-1}}.
    \label{eq:m1m2m3}
\end{align}
which are required to find the drive parameter $\beta_j$ for the $j$th iteration.  
Moreover, from Eq. \ref{Eq.Iq.var},
\begin{align}
I_Q(j) &= 4 (M_{4,j} - M_{3,j}^2),~\mbox{where,}
\nonumber \\
M_{4,j} &= \sum_{ik} \expv{\sigma_{zi} \sigma_{zk}}_{\psi_j} = \expv{O_4}_{\psi_{j}}. 
\label{eq:m4}
\end{align}
Thus, depending on the qubit architecture, the above four types of expectation values $\{M_{i,j}\}$  can be estimated directly or by measuring expectation values $\{O_i\}$ of the above set of observables in the $j$th iteration. 

Fig. \ref{fig:flowchart}(a) shows the entire QASPR flowchart. 
The corresponding measurement circuits are illustrated in Figs. \ref{fig:flowchart} (b) and (c) for two and $N$ qubits respectively. In the following, we describe implementations of QASPR.

\section{QASPR with IBM AER simulator}
We now describe QASPR implementations with the IBM Qiskit AER simulator for register sizes $N=2$ to $N=6$ qubits, each starting with the $\ket{+^{\otimes N}}$ state. We implemented 100 iterations of QASPR, wherein the iterative measurements of $\{M_{i,j}\}$ are implemented with the measurements described in Figs. \ref{fig:flowchart}(b,c) with finite-shot sampling of 4096 shots. 
We consider $H_e = \Omega \sum_i \sigma_{zi}$ and $H_d = \sum_i \sigma_{yi}$, and expect to reach the optimal sensing state $\ket{G_\phi}$.  

The results are shown in Fig. \ref{fig:AERpurestate}.  For all the register sizes, we observe a clear monotonic growth of QFI (Fig. \ref{fig:AERpurestate}(a)) indicating an asymptotic convergence towards the GHZ state.  
At the end of QASPR, we additionally perform quantum state tomography (QST) to reconstruct the final state $\ket{\psi_{l}}$ (for $l=100$) and quantify its overlap with the expected state $\ket{G_\phi}$ in terms of state fidelity 
$F_{GHZ} = \vert \inpr{\psi_l}{G_\phi} \vert^2$.  The barplots in Fig. \ref{fig:AERpurestate}(a) showing the real parts of the density matrices $\outpr{\psi_l}{\psi_l}$ clearly display the growth of GHZ components $\ket{0^{\otimes N}}$ and $\ket{1^{\otimes N}}$. It should be noted that, although complete QST is performed for verification and identification of the final state, it is not required for QASPR.

Fig. \ref{fig:AERpurestate}(b) plots the final QFI versus the register size $N$ and compares the scaling achieved with QASPR with SQL and HL.  We observe that QASPR takes quantum sensing closer to HL even for six qubits within 100 iterations.  Fig. \ref{fig:AERpurestate}(b) also plots $F_\mathrm{GHZ}$ versus the register size.  Although the fidelity appears to decrease with $N$, the positive slopes of $I_Q$ for higher qubit numbers in Fig.  \ref{fig:AERpurestate}(a) indicate the potential for improvement with higher iterations.

\begin{figure*}[t]
    \centering
    \includegraphics[width=0.8\linewidth]{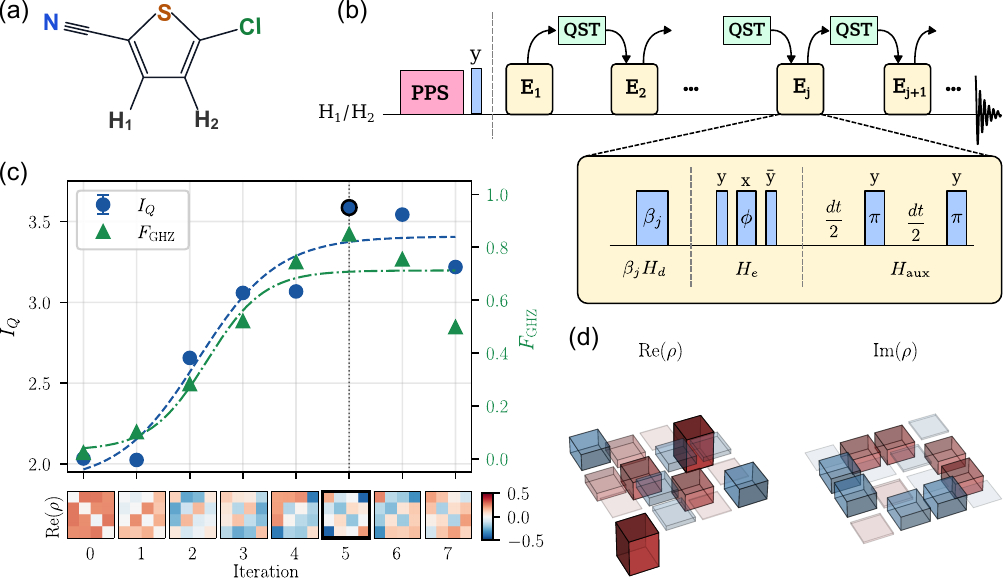}
    \caption{
    (a) Molecular structure of chlorothiophene-2-carbonitrile showing two $^1$H nuclear spin qubits.  (b) NMR pulse-sequence for QASPR.  (c) QFI $I_Q$ and the fidelity $F_\mathrm{GHZ}$ plotted versus iteration number $j$.  The colormaps at the bottom represent the real parts of the density matrix at each iteration.  Both $I_Q$ and $F_\mathrm{GHZ}$ attain their highest values at the fifth iteration, and the corresponding colormap is highlighted. (d) The traceless real and imaginary parts of the density matrix corresponding to the fifth iteration.}
    \label{fig:nmr_exp_2spin}
\end{figure*}

\section{Extending QASPR to mixed states}
We now show that QASPR can work even for mixed initial states.
T{\'o}th and Apellaniz \cite{quantsens_review} have shown that the variance 
$(\Delta H_e)^2$ upper bounds QFI for a mixed state $\rho$, i.e.,
\begin{equation}
    I_Q(\rho,H_e) \leq 4(\Delta H_e)^2,
\end{equation}
where $I_Q$ refers to Eq. \ref{eqn_generalQFI}. Therefore, the same form of the drive parameter $\beta(t)$ in Eq. \ref{eq:betaj} evaluated for the mixed state $\rho$ can also be used to adaptively increase QFI under successive applications of QASPR. To demonstrate this, we perform numerical simulations on an ensemble of diagonal quantum states with randomly perturbed Boltzmann-like probability distributions.  In order to keep the random diagonal states farther from the maximally mixed state $\mathbbm{1}/2^N$, we kept distributions weighted towards the computational basis state \(\ket{0^{\otimes N}}\), with probabilities roughly decreasing with increasing Hamming weight, while randomness ensures that the sampled states have distinct probability profiles. Before starting QASPR iterations, we prepare superposition states by applying a $90^\circ_y$ pulse on the random diagonal states.

Fig. \ref{fig:mixed}(a) shows the evolution of $I_Q$ versus iteration number for registers with 2–6 qubits. The bands representing the variations across the sampled states and the solid line representing the average $I_Q$ reveal a consistent growth of QFI with successive iterations. Notably, the average QFI broadly tracks the upward trend in the upper bound given by the variance $4(\Delta H_e)^2$ (dashed lines), while remaining below it. Fig. \ref{fig:mixed}(b) shows the final fidelities $F_\mathrm{GHZ}$ at the end of 100 iterations, which, as expected, are lower compared to those of pure states in Fig. \ref{fig:AERpurestate}(b).
These observations establish the robustness of QASPR across a broader family of quantum states.

\section{QASPR with a 2-qubit NMR Register}
We now describe the experimental implementation of QASPR on a 2-qubit NMR register formed by the two spin-1/2 $^1$H nuclei of 5-chlorothiophene-2-carbonitrile (see Fig. \ref{fig:nmr_exp_2spin}(a)).
All the experiments were carried out on a 400 MHz Bruker NMR spectrometer at an ambient temperature of 298 K. The system and other Hamiltonians are of the form  
\begin{align}
H_{\mathrm{sys}}
&=H_\mathrm{aux}
-\pi\delta\left(\sigma_{z1}
-\sigma_{z2}\right),
\nonumber
\\
H_{\mathrm{aux}}
&=
\frac{\pi J}{2}\sigma_{z1}\sigma_{z2},
\nonumber
\\
H_{d}
&=\frac{1}{2}\left(
\sigma_{y1}+\sigma_{y2}
\right),
\nonumber
\\
H_{e}
&=\frac{\Omega}{2}\left(
\sigma_{z1}+\sigma_{z2}
\right),
\label{eq:hsysauxde}
\end{align}
where $J = 4.1$ Hz is the indirect spin-spin coupling constant, and $\delta=221.2$ Hz is the chemical shift difference \cite{levitt_spin_2008}.  The above choice of $H_\mathrm{aux}$ ensures entangling evolutions, thus allowing the use of only local Hamiltonians for drive.

The NMR pulse sequence for QASPR is shown in Fig. \ref{fig:nmr_exp_2spin}(b).  Starting from the thermal state $\sigma_{z1}+\sigma_{z2}$, we prepare the pseudopure state corresponding to $\ket{00}$ following the procedure described in Ref. \cite{pseudo-prep} and apply a $90^\circ_y$ pulse to prepare the initial state $\ket{\psi_0} = \ket{++}$. 
Note that $H_\mathrm{aux}$ can be realized by evolving $H_\mathrm{sys}$ and refocusing the chemical shift using a $\pi$ pulse as shown in Fig. \ref{fig:nmr_exp_2spin}(b). In the NMR experiments, we performed QST \cite{Nielsen_Chuang_2010, singha_roy_density_2010}, and then extracted the expectation values $\{M_i\}$ of Eqs. \ref{eq:m1m2m3} and \ref{eq:m4}.  We again note that while the QST  allows us to determine QFI $I_Q$ (Eq. \ref{Eq.Iq.var}) and also track the complete state evolution in terms of the fidelity $F_\mathrm{GHZ}$, it is not a necessary step for QASPR.

Fig. \ref{fig:nmr_exp_2spin}(c) shows the growth of QFI $I_Q$ as well as $F_\mathrm{GHZ}$ versus iteration number.  Both of these quantities attain their maximum values at the fifth iteration, and then onwards deteriorate.  Fig. \ref{fig:nmr_exp_2spin}(c) also displays colormaps corresponding to the real part of the traceless density matrix reconstructed by QST at each iteration.  The fifth iteration corresponds to the maximum fidelity of more than 0.8 with the GHZ state $\ket{G_\phi}$ and is highlighted in the colormap, and its traceless real and imaginary parts are shown in Fig. \ref{fig:nmr_exp_2spin}(d).  Here, the main experimental limitations include errors in the initial state preparation, control errors such as RF inhomogeneity, and decoherence of the two-qubit system.

\section{Conclusions and Outlook}
In this work, we have introduced the Quantum
Adaptive Sensing PRotocol (QASPR), a measurement-based feedback strategy for the preparation of optimal probe states for quantum sensing. The protocol iteratively steers the probe state towards higher quantum Fisher information (QFI) by applying a drive Hamiltonian, constructed based on the measurement results of certain observables.

We have described the successful demonstrations of QASPR starting from a pure $\ket{+^{\otimes N}}$ state of an $N$-qubit register with up to six qubits using IBM AER simulations.  The results revealed a steady increase in QFI with successive iterations, accompanied by convergence of the probe states towards the optimal sensing state, i.e., the GHZ state.  We thus demonstrated that the protocol significantly exceeds the standard quantum limit (SQL), while approaching the Heisenberg limit (HL). Furthermore, we have investigated the effectiveness of the protocol for mixed states through numerical simulations involving multiple randomly generated Boltzmann-like mixed states for up to six qubits. The results exhibit a similar growth of QFI, together with increasing fidelity towards the GHZ state, demonstrating the applicability of the protocol beyond pure state settings.

Finally, we have experimentally demonstrated QASPR on a two-qubit NMR register, wherein it approached the GHZ state with a fidelity exceeding 0.8 within five iterations, even in the presence of experimental control errors as well as decoherence.  Further improvements in the experiments can be realized by incorporating composite pulses and other quantum control techniques.  

Several directions remain open for further investigations. The protocol can be extended to multiple drives for converging to optimal states under a complex encoding Hamiltonian. Furthermore, an interesting extension would be to derive  QASPR scheme under the GKSL master equation using the mixed-state formalism for QFI \cite{lindblad_generators_1976, gorini_completely_1976}. This may result in the preparation of probe states that retain high QFI even under noise \cite{sudha_dicke_2026}. Finally, experimental validations on more complex quantum sensing scenarios would be an important step towards establishing the practical utility of the proposed approach. \\

\section*{Acknowledgment}
Authors acknowledge valuable discussions with K. B. Harikrishnan.
V.V. acknowledges the University Grants Commission (UGC) Fellowship No.
MR22031373. We thank the National Mission on Interdisciplinary Cyber-Physical Systems for funding from the DST, Government of India, through the I-HUB Quantum Technology Foundation, IISER-Pune. ChatGPT (OpenAI) and Claude (Anthropic) were used for limited coding assistance during this research. All AI-generated code was reviewed, modified where necessary, and verified by the authors. The authors take full responsibility for the results and contents of this manuscript.

\bibliography{ref_}

\end{document}